\documentclass[10pt,letterpaper]{article}
\usepackage[top=0.85in,left=1.75in,footskip=0.75in,marginparwidth=2in]{geometry}

\usepackage[utf8]{inputenc}
\usepackage{float}
\usepackage{multirow}
\usepackage{array}

\usepackage{cite}

\usepackage{nameref,hyperref}

\usepackage[right]{lineno}

\usepackage{microtype}
\DisableLigatures[f]{encoding = *, family = * }

\raggedright
\usepackage{changepage}

\usepackage[aboveskip=1pt,labelfont=bf,labelsep=period,singlelinecheck=off]{caption}
\usepackage{amsmath}

\makeatletter
\renewcommand{\@biblabel}[1]{\quad#1.}
\makeatother

\usepackage{lastpage,fancyhdr,graphicx}
\usepackage{epstopdf}
\fancyheadoffset[L]{2.25in}
\fancyfootoffset[L]{2.25in}

\usepackage{color}

\definecolor{Gray}{gray}{.25}

\usepackage{graphicx}

\usepackage{sidecap}

\usepackage{wrapfig}
\usepackage[pscoord]{eso-pic}
\usepackage[fulladjust]{marginnote}
\reversemarginpar

\begin{document}
\vspace*{0.35in}

\begin{flushleft}
{\Large
\textbf\newline{A Multi-modal Framework for Analyzing Factors of Advertisement Liking and Prediction of Purchase Intent Through Emotionomics.}
}
\newline
\\
Chandan Kumar Saha 1\textsuperscript{1},
Shahan Jamil Bhuiyan 1\textsuperscript{2},
Syeda Tanzina Farhin Toma 1\textsuperscript{3},
Tahmid Dawood 1\textsuperscript{4},
Md. Golam Rabiul Alam 1\textsuperscript{5},
Farhan Faruk 1\textsuperscript{6},

\bigskip
\bf{1} CSE Department, BRAC University, Dhaka, Bangladesh

\bigskip
* chandansaha900@gmail.com

\end{flushleft}

\section*{Abstract}
Strategy of marketing has become a new challenge in the modern world. As global markets evolve, consumer preferences are also changing; therefore, to capture buyer attention, organizations are updating their policies of marketing based on the choice of user to increase sales potential. Advertisements are the primary method for products promoting and today it is available in every platform of media. While reaching consumer was always the goal, it was unclear which specific advertising factors drove the greatest impact. To address this research gap, this study examines the key drivers of successful advertising and identifies the specific factors that create a positive perception among consumers. By leveraging supervised machine learning algorithms, robust feature extraction methods, and advanced analytics, we identified the key determinants of "ad liking" and successfully predicted purchase intention through emotionomics. Ultimately, our findings reveal how multi-sensory and affective factors contribute to an advertisement's overall commercial success, providing actionable insights for designing more effective, data-driven marketing campaigns.

\bigskip
{Keyword: Advertisement,Emotion, EEG, Factor Analysis}


\section{Introduction}
Advertising constitutes a fundamental medium of communication between manufacturers and consumers   \cite{EconomicTimesAdvertising}. Within an increasingly saturated global market, the commercial viability of newly developed products is heavily contingent upon the efficacy of strategic promotional initiatives. Although modern organizational structures rely on the synergy of multiple essential functions—including Finance, Human Resource Management (HRM), and Information Technology (IT)—the marketing sector is uniquely tasked with driving revenue and market penetration. Data derived from US-based industrial surveys suggest that established firms typically allocate approximately 10–12\% of their total revenue to marketing expenditures. Startups may initially earmark a more conservative 2–3\% of their budget for advertising while organizations operating within highly competitive sectors may increase this allocation to as much as 20\% to maintain market share\cite{ChronMarketingBudget}.

Emotion in favor of logic and performance has been overlooked for far too long. Breakthroughs in neuroscience have shown that people are primarily emotional decision-makers. This idea has not yet been embraced by many businesses, which dismiss emotion in favor of logic and performance. There are even fewer people acting on it. Emotionomics looks at motivation in terms of both consumer and workplace business opportunities. The emotional value of a product will make a difference in today’s highly competitive marketplace where many goods look alike. In fact, there is no question that an organization with an emotionally involved workforce will gain a competitive advantage. Dan Hill’s book, \textit{Emotionomics: Leveraging Emotion for Business Success}, is based on observations learned from facial coding—the only realistic way to measure and track emotional responses from customers and employees. It shows how passion for business success can be influenced by product design, advertising, customer satisfaction, revenue, workforce management and  branding. Emotion counts, and this book will not only help companies move closer to customers and employees, but will also help them move ahead of competitors \cite{Hill2009Emotionomics}.

The strategic significance of advertising in maintaining corporate viability is well-established. For emerging enterprises, effective promotional strategies are particularly critical, as the failure to implement a robust advertising framework often results in substantial financial instability. While organizations comprise multifaceted departments, the efficacy of marketing directly correlates with market penetration and sustained profitability. However, consumer engagement remains a selective process; despite the high volume of commercial content, only a fraction of advertisements successfully captures consumer attention. In 2025, from an US report Table \ref{tab1}  shows that, there were some top companies they invested billions of dollar for  advertisement purpose  \cite{adage2025leading}.

\begin{table}[h]

\centering
\caption{The top spenders on advertisement in 2025}
\label{tab1}
\begin{tabular}{|l|l|}
\hline
\textbf{Company Name}  & \textbf{Spend on Advertise (\$ Billion)} \\ \hline
Amazon                 & \$21.4                                   \\ \hline
Alibaba Group          & \$15.7                                   \\ \hline
L'Oréal                & \$15.2                                   \\ \hline
Procter \&Gamble Co.   & \$11.10                                   \\ \hline
Unilever               & \$8.5                                   \\ \hline
Samsung                & \$5.3                                   \\ \hline
Coca-Cola              & \$5.15                                   \\ \hline
Nike                   & \$4.1                                   \\ \hline
\end{tabular}

\end{table}

The contemporary global market is changing rapidly, largely driven by evolving consumer behavior. In response to these shifts, organizations must continuously innovate and develop utilitarian goods; however, the successful introduction of these products to the target audience remains critically dependent on strategic advertising. Previous studies have extensively explored advertisement click-through rate prediction, consumer segmentation, purchasing behavior, and affect recognition using machine learning, clustering, and EEG-based approaches. These studies primarily focus on predicting advertisement engagement, identifying consumer segments, or recognizing emotional responses rather than systematically investigating the combined influence of psychological, emotional, and advertisement-related factors on consumer purchase decisions and advertisement effectiveness. Although EEG-based studies demonstrate the potential of physiological signals to capture advertisement-induced emotions, the integration of EEG-derived emotional responses with survey-based consumer perceptions remains relatively underexplored. Therefore, a research gap exists in developing an integrated, data-driven framework that combines textual survey responses and EEG-based emotional features to identify the factors influencing advertisement liking, consumer impressions, and purchase intentions, while also enabling a more comprehensive understanding of consumer heterogeneity and advertisement effectiveness. To address these limitations, this study investigates three primary research questions: Firstly, what latent factors underlie self-reported advertisement liking among adults, as measured by responses to video advertisements? Secondly, to what extent do self-reported valence and arousal, measured on the Self-Assessment Manikin(SAM) scale, predict stated purchase intent? Finally, to what extent do EEG-derived features recorded during advertisement viewing predict stated purchase intent? 

\subsection{To overcome these issues:}

\begin{itemize}
    \item We propose a multi-modal framework that connects conventional marketing feedback with consumers' physiological responses, offering a more comprehensive understanding of advertising effectiveness.
\end{itemize}

\begin{itemize}
    \item We present a comprehensive data collection approach combining textual survey data from participants and physiological measurements via Electroencephalography (EEG) sensors from a subset of  individuals. This integrated approach captures both consumers’ self-reported opinions and their underlying neurobiological l responses, providing a more holistic view of consumer behavior.
\end{itemize}

\begin{itemize}
    \item 	This study introduces a predictive model for purchase intent grounded in "emotionomics" by mapping biosensor-derived signals to the valence and arousal dimensions of human emotions.
\end{itemize}

\begin{itemize}
    \item 	We provide a comparative framework, that aligns specific advertising factors with predicted success rates. This allows organizations to move beyond trial-and-error marketing and adopt data-driven policies that mitigate the risk of overlooked advertisements.
\end{itemize}

\begin{figure} [H]
    \centering
    \includegraphics[width=\columnwidth]{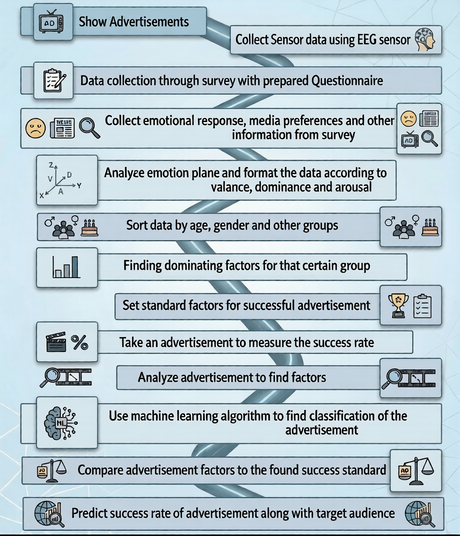}
    
    \caption{System Overview}
    \label{fig1}
    
\end{figure}

Figure \ref{fig1} shows the system overview. The system will follow the above-mentioned steps to fulfill our purpose of predicting the success rate of any advertisement.

\section{Literature Review}

\cite{Alam2016HRIS} et al. investigated the key determinants shaping administrative adoption decisions of Human Resource Information Systems (HRIS) across hospitals in Bangladesh by integrating the Technology Organization Environment (TOE) framework and the Human Organization Technology fit (HOT fit) model.  By analyzing survey data from 383 private hospitals categorized into three implementation stages such as adopters, prospectors, and laggards, the authors evaluated thirteen distinct factors across human, technological, organizational, and environmental dimensions. Their findings demonstrate that the technological dimension exerts the primary influence on HRIS adoption, followed by organizational, human, and environmental domains. Specifically, IT infrastructure, top management support, IT capabilities of staff, perceived cost, and competitive pressure emerged as the five most critical factors driving HRIS adoption. Ultimately, the study highlights that cross-group differences exist at varying levels of HRIS implementation, underscoring the necessity of tailored technical infrastructures and institutional support to advance healthcare management systems in developing nations. 

\cite{McMahan2013AdClick} et al. investigated the problem of advertisement click-through rate (CTR) prediction in a large-scale industrial setting. The study focused on the practical challenges of predicting whether users would click on sponsored advertisements using massive and highly sparse datasets. The authors employed the FTRL-Proximal online learning algorithm, which demonstrated effective sparsity and convergence properties and was suitable for continuously updating models with large volumes of advertising data. In addition to prediction accuracy, the study emphasized important real-world considerations, including memory efficiency, model performance evaluation, probability calibration, confidence estimation, and automated feature management. The findings highlighted that successful ad click prediction requires not only effective machine learning algorithms but also efficient engineering techniques to handle the complexity and scale of real-world advertising systems.

\cite{Govindasamy2018Wine} et al. evaluate consumer purchasing behavior and market dynamics within the regional wine industry by applying cluster analysis to segment wine consumers in the Mid-Atlantic region of the United States. Utilizing survey data, the authors group consumers into distinct behavioral and demographic clusters based on key variables such as consumption frequency, purchasing occasions, price sensitivity, and preferences for local wines. Their empirical findings highlight substantial market heterogeneity, demonstrating that distinct consumer tiers—such as high-frequency "super core" drinkers compared to price-sensitive or occasional buyers—differ significantly in their drivers for wine purchases and sensitivity to brand, origin, and price. Consequently, the study emphasizes the necessity for wineries and regional marketers to move away from standardized marketing and instead adopt targeted, segment-specific strategies to optimize sales, foster brand loyalty, and enhance the competitiveness of local wine producers. 

\cite{Shukla2017Affect} et al. present a pioneering framework for computational advertising by investigating affect recognition (AR) in video advertisements through both content-centric (audio-visual features) and user-centric (electroencephalogram, or EEG, signals) modalities. To overcome the high subjective variance in emotional perception, the authors compile a curated affective advertisement dataset comprising commercial ads that evoke concordant emotional responses across expert and naive annotators along the arousal-valence spectrum. Their experimental evaluation demonstrates that deep convolutional neural network (CNN) feature representations outperform conventional hand-crafted audio-visual descriptors for content-centric AR, while multi-task learning frameworks further enhance classification accuracy by leveraging visual similarities among emotionally homogeneous ads. Furthermore, user-centric physiological EEG signals demonstrate superior capability in capturing ad-induced emotions compared to purely content-based methods, underscoring the potential of multimodal and affective analytics to optimize ad placement, viewer engagement, and target ad delivery within computational advertising systems.

\cite{Turcinek2012Cluster} et al. investigated the application of cluster analysis in consumer behavior research, highlighting its usefulness in identifying distinct groups of consumers based on similarities in their characteristics and purchasing behaviors. The study demonstrated that clustering techniques can support market segmentation by categorizing consumers into meaningful groups, enabling researchers and businesses to better understand diverse consumer preferences and decision-making patterns. Their findings suggest that cluster analysis is an effective data-driven approach for analyzing complex consumer behavior and can assist organizations in developing more targeted marketing strategies. 

\cite{Bafghi2016Clustering} et al. addresses the limitations of traditional customer segmentation models—which predominantly rely on basic demographic traits and generalized lifestyles—by presenting an evolutionary, data-driven framework that clusters customers according to actual purchasing behavior. By integrating genetic algorithms (GAs) into the customer relationship management (CRM) pipeline, the study overcomes the convergence issues and local optima sensitivity common to conventional clustering techniques like standard K-Means. The optimization capabilities of the genetic algorithm allow for dynamic search across high-dimensional behavioral feature spaces, leading to well-defined customer clusters. Ultimately, the research demonstrates how evolutionary optimization can capture complex, evolving shopping patterns, enabling businesses to execute targeted marketing strategies and enhance customer retention through personalized interactions.

\cite{Neunhoeffer2018Sharing} et al. investigated consumer attitudes toward peer to peer sharing by applying cluster analysis to data collected from a large-scale online survey of 745 participants. The study identified five key dimensions influencing consumer attitudes, including concerns, perceived benefits,specific factors of product , social aspects, and preferences related ownership . Based on these dimensions, the researchers classified consumers into four distinct groups: Social Enthusiasts, Conflicted Materialists, Skeptic Ascetics, and Individualistic Refuseniks. The findings demonstrated that consumers differ significantly in their motivations, attitudes, demographic characteristics, and sharing behaviors. The study highlights the usefulness of cluster analysis for consumer segmentation and suggests that peer-to-peer sharing platforms can develop more effective marketing strategies and business models by targeting consumers according to their specific motivational patterns. 

\cite{Rathore2014GECC} et al. address the high dimensionality and complexity inherent in microarray data for cancer diagnosis . It introduced the Gene Expression Based Ensemble Classification of Colon Samples (GECC) framework to differentiate between normal and malignant colon tissue. To overcome the "curse of dimensionality," the proposed approach incorporates diverse feature extraction and selection techniques—including Chi-Square, F-Score, Principal Component Analysis (PCA), and Minimum Redundancy Maximum Relevancy (mRMR)—to isolate discriminative biomarkers from high-dimensional datasets. The method subsequently employs a majority-voting ensemble of Support Vector Machines (SVMs) leveraging multiple kernel functions (linear, polynomial, radial basis function, and sigmoid), thereby creating a richer and more robust decision space than traditional single-classifier approaches. Evaluated across multiple colon and binary-class microarray datasets, GECC demonstrated superior predictive performance and computational efficiency compared to standalone classifiers, establishing the utility of multi-kernel ensemble strategies paired with targeted feature selection in genomic classification workflows.

\cite{Koelstra2012DEAP} et al. introduced the DEAP database, a widely benchmarked multimodal dataset designed for human affective state analysis and implicit tagging. The authors collected continuous electroencephalogram (EEG) and peripheral physiological signals from 32 participants (alongside frontal facial videos for 22 of them) while they watched 40 music videos of  one minute, selected via an affective tag retrieval method. Each participant evaluated their emotional experience across valence, arousal, dominance, like/dislike, and familiarity dimensions using self-assessment manikins. Beyond making the repository publicly available, the study demonstrated single-trial classification of valence, arousal, and liking by integrating features from EEG, peripheral physiological responses, and multimedia content analysis, establishing decision-level fusion across modalities as an effective approach to enhance emotion recognition accuracy in affective computing.

\section{Methodology}

\begin{figure} [h]
    \centering
    
    \includegraphics[width=\columnwidth]{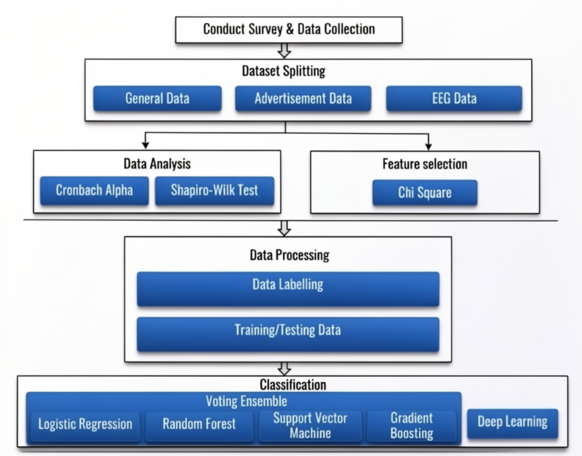}
    \caption{Top level overview of the proposed system}
    \label{2}
\end{figure}

Figure \ref{2}    is the methodology of our research. The proposed methodology follows a structured pipeline that begins with data collection through surveys. For the textual dataset, each participant will watch an advertisement video from 10 advertisement and subsequently respond to a set of survey questions based on their perceptions and reactions to the advertisement. The resulting information will be categorized into general, advertisement-specific, and SAM scale datasets.  Moreover, an additional group of participants (distinct from the previous participants) will watch all 10 videos. Each participant will view the complete set of videos while their neural activity data will be recorded using EEG sensor for subsequent analysis.   To ensure empirical rigor, the data undergoes analysis using Cronbach’s Alpha for reliability and Shapiro-Wilk for normality, alongside Chi-Square used for selection of features to identify the most important features. The refined data are then processed through labeling and partitioned into training and testing sets to feed the final classification stage. This concluding phase evaluates the performance of some distinct machine learning models such as Logistic Regression, Support Vector Machine (SVM), Random Forest, Gradient Boosting Using voting ensemble technique, 1D-CNN and EEGNet to accurately categorize the research outcomes.

\begin{figure}[h!]
    \centering
    \includegraphics[width=.8\linewidth]{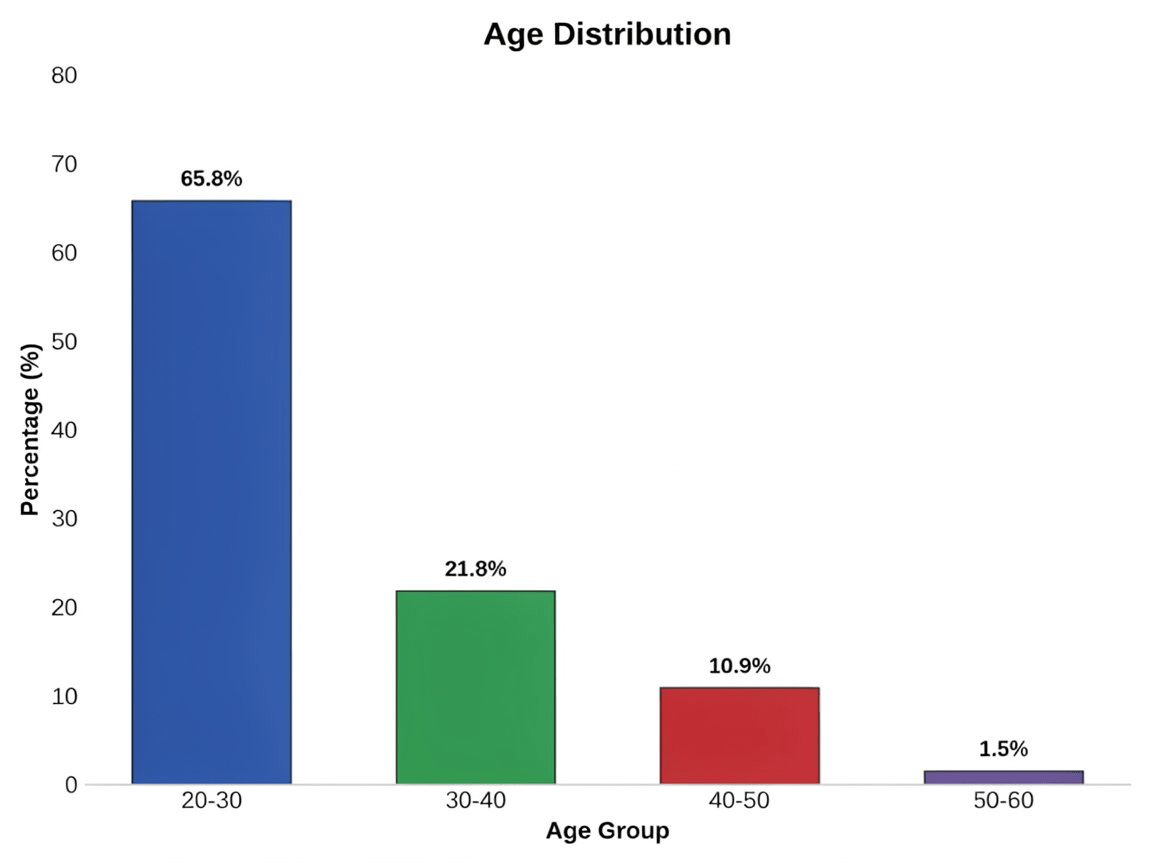}
    \caption{Age of participants}
    \label{fig3}
\end{figure}

\begin{figure}[h!]
    \centering
    \includegraphics[width=0.8\linewidth]{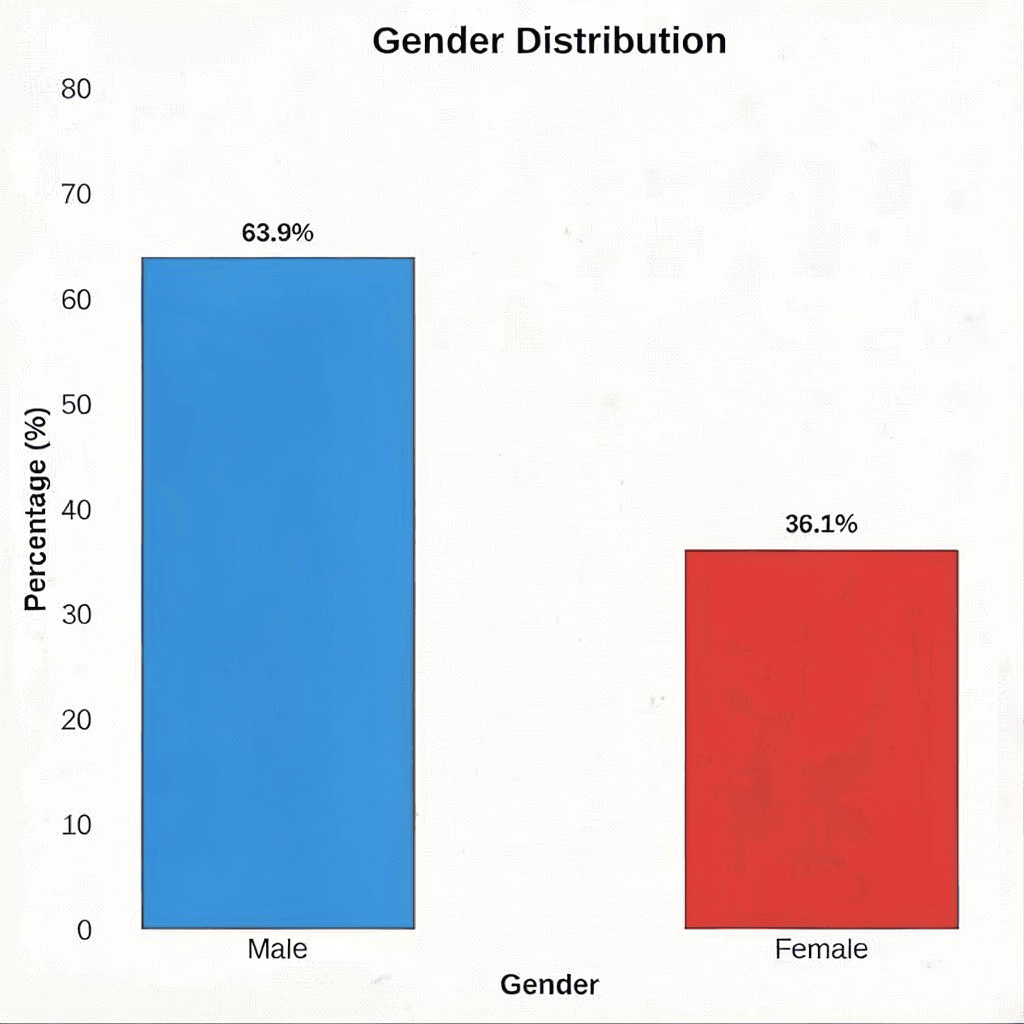}
    \caption{Gender of participants}
    \label{fig4}
\end{figure}

\begin{figure}[h!]
    \centering
    \includegraphics[width=1\linewidth]{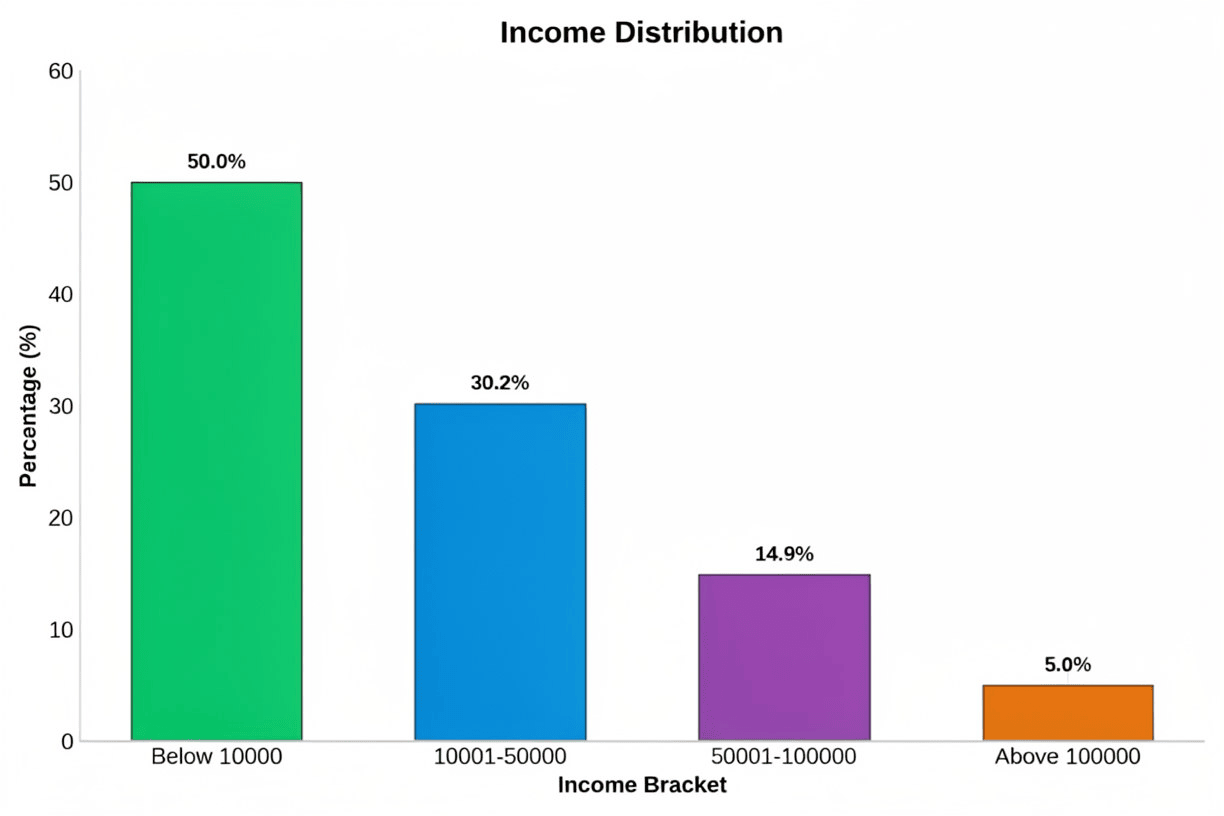}
    \caption{Income of participants}
    \label{fig5}
\end{figure}

\begin{figure}[h!]
    \centering
    \includegraphics[width=1\linewidth]{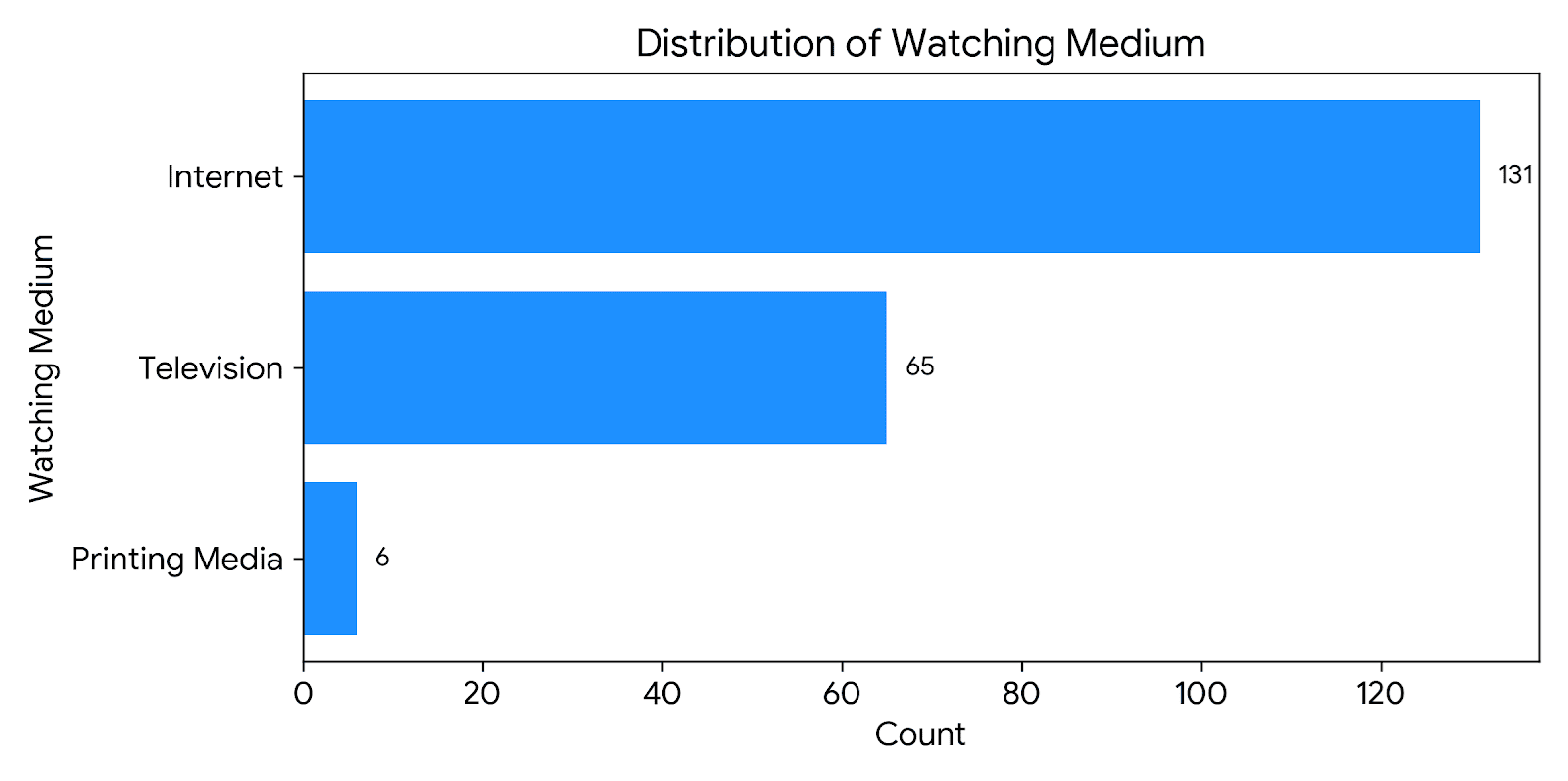}
    \caption{Medium of  watching advertisement}
    \label{fig6}
\end{figure}

We had collected survey based quantitative data and EEG sensor based psychological data from the participants. The demographic information of the participants e.g.  age, gender, salary and the medium of watching advertisements . We conduct survey from 202 different people for textual dataset. Figure below shows that \ref{fig3}  ,\ref{fig4} ,\ref{fig5}  and\ref{fig6}   shows  participants age, gender, income and medium of watching.

\vfill\pagebreak
\subsection{System Model}
\begin{figure}[h!]
        \centering
        \includegraphics[width=\linewidth]{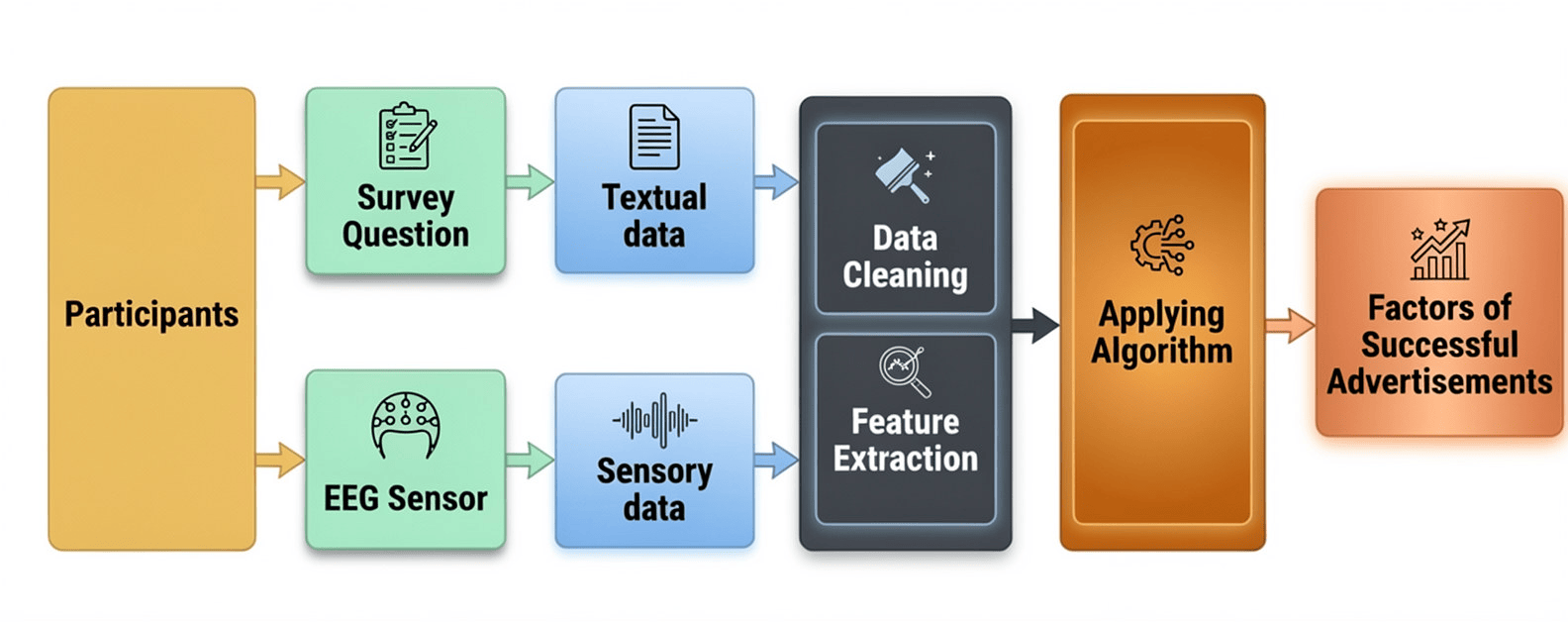}
        \caption{System Model of Finding Factors}
        \label{fig7}
\end{figure}

\begin{figure}[h!]
    
        \centering
        \includegraphics[width=\linewidth]{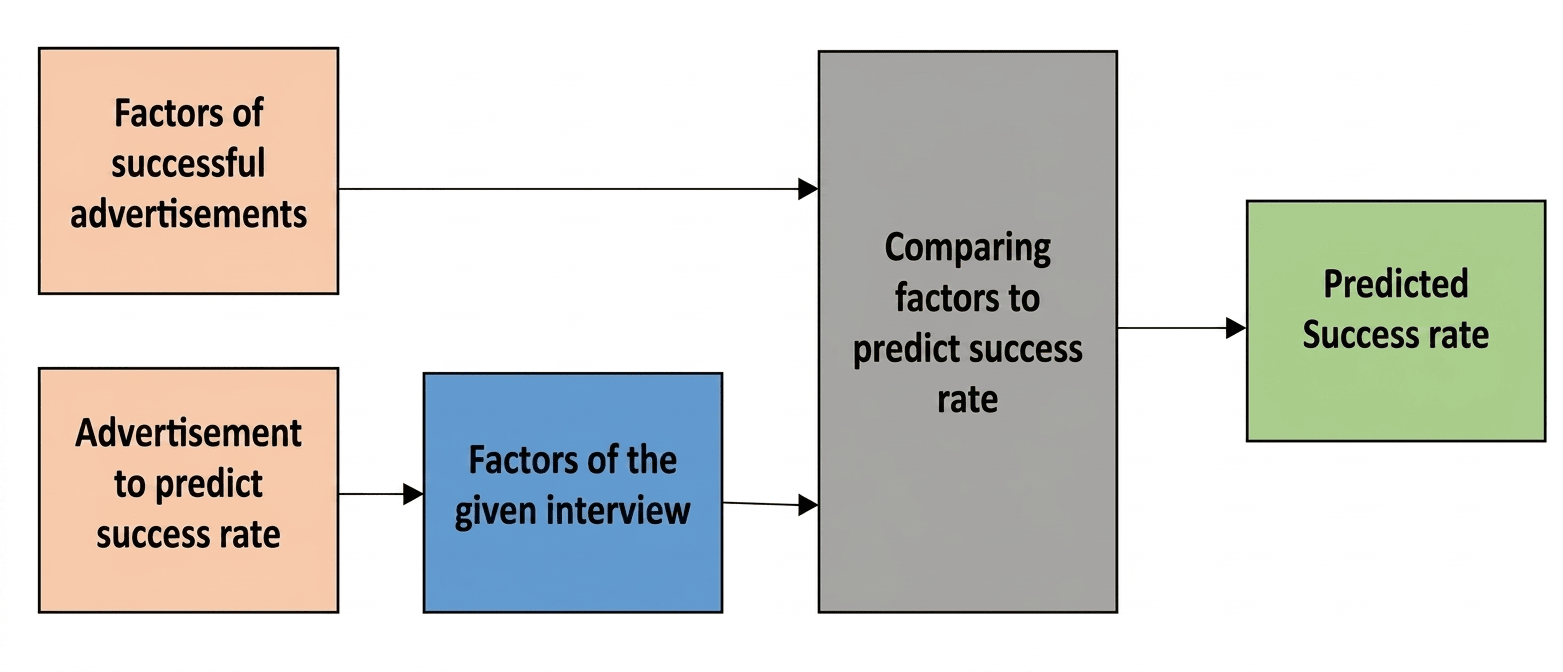}
        \caption{System Model of Success Rate Prediction}
        \label{fig8}
\end{figure}

Figure \ref{fig7} shows the methodology of our research. Primarily, we are collecting data from general people like users and experts.

Figure \ref{fig8} shows  the process of comparing the factors of the advertisements with the factors of standard advertisement. This will help to predict the advertisement success rate . For predicting the success rate, we need both textual data and the human emotion data collected through sensor.

\subsection{Sample size selection method}
The sample size for this study was determined by using the rule of thumb method. The sample size required for Factor Analysis, including Exploratory Factor Analysis (EFA) and Confirmatory Factor Analysis (CFA), depends on the total number of survey items (questions or variables) used to measure the constructs, such as advertisement liking, purchase intent, and emotionomics dimensions. The commonly recommended ratio for this method is 1:10, meaning that ten participants are required for each survey item. In this study, 20 questionnaire items were used to identify the factors influencing advertisement liking. Therefore, the standard required sample size for the survey-based data was calculated as 20 × 10 = 200 participants. In-total we have collected 202 participants data.

\subsection{Data Collection Environment}
We collect textual dataset from online and offline survey. To ensure high-quality EEG sensor data collection, we recorded measurements in a calm and cozy room designed to provide a comfortable environment for the participant. 

\subsubsection{Textual Dataset Description and Visualization:} Since there was no existing dataset available for our research, we had to create two types of datasets specifically for this study: a survey-based dataset and an EEG-based dataset. Both datasets were developed from scratch. We designed specific fields to collect the necessary information and conducted a survey involving 202 participants. Based on the responses and the main objectives of our research, first we developed the survey-based textual dataset.

The survey-based dataset contains fourteen major features that represent important characteristics of advertisements. These features were selected based on the factors considered relevant to advertisement effectiveness and it also used as the primary features in our dataset. Mainly, we aimed to address two problems. The first was to determine the purchase rate by analyzing different advertisement-related factors. The second was to identify the features that contribute to creating a positive impression of advertisements among people. Although not every advertisement necessarily contains all of these factors, they may contribute to making an advertisement more successful.

As mentioned in the questionnaire description, we used a Likert scale to collect responses to questions related to advertisements, along with the SAM (Self-Assessment Manikin) scale for evaluating emotional responses. For the Likert-scale questions, participants selected one of five options: Strongly Disagree, Disagree, Neutral, Agree, and Strongly Agree. Based on these responses, we converted the values into a numerical scale ranging from 1 to 5. Specifically, Strongly Disagree was assigned a value of 1, Disagree was assigned 2, Neutral was assigned 3, Agree was assigned 4, and Strongly Agree was assigned 5.

The dataset contains two target columns: Purchased and Impression. We analyzed both of these columns to address our research objectives. Except for these target variables, the feature values in the dataset range from 1 to 5. The Purchased column also contains five possible values but in the result analysis part we have converted it into three possible values: 0, 1, and 2. Here, 0 represents not being interested in purchasing, 1 represents being interested in purchasing, and 2 represents a neutral response. Similarly, the Impression column also contains five possible values but in the result analysis part we have converted it into three possible values: 0, 1, and 2, where 0 represents a negative impression, 1 represents a positive impression, and 2 represents a neutral impression. 

\begin{figure} [h!]
    \centering
    \includegraphics[width=1\linewidth]{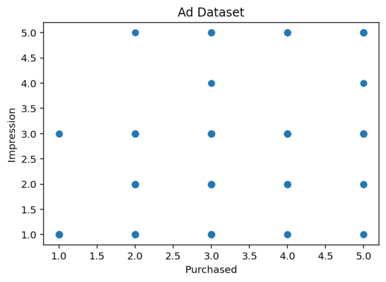}
    \caption{Textual data visualization using Scatter Plot }
    \label{fig9}
\end{figure}

\begin{figure} [h!]
    \centering
    \includegraphics[width=1\linewidth]{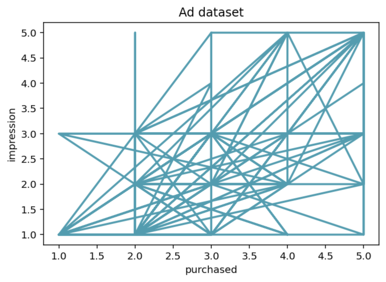}
    \caption{Textual data visualization using Line Chart }
    \label{fig10}
\end{figure}

\begin{figure} [h!]
    \centering
    \includegraphics[width=1\linewidth]{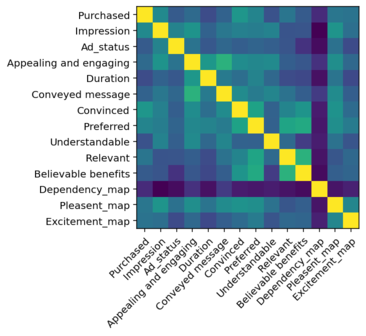}
    \caption{Textual data visualization using  Heat Map }
    \label{fig11}
\end{figure}

\begin{figure}[h!]
    \centering
    \includegraphics[width=1\linewidth]{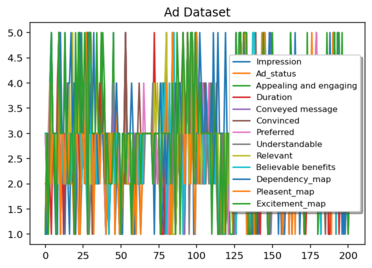}
    \caption{Textual data visualization using Line Plot}
    \label{fig12}
\end{figure}

\begin{figure} [h!]
    \centering
    \includegraphics[width=1\linewidth]{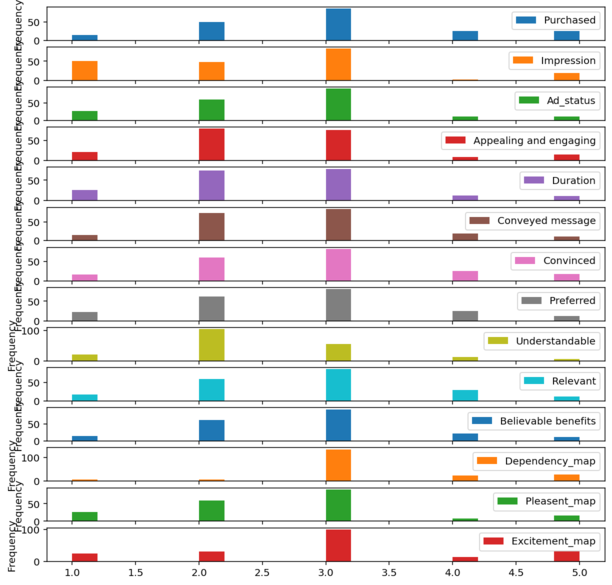}
    \caption{Textual data visualization using Histogram }
    \label{fig13}
\end{figure}

This approach allows us to examine the factors associated with purchase intention and advertisement impressions more effectively. Ultimately, this analysis may help us achieve better predictive accuracy and identify the advertisement factors that are more preferable and effective among consumers.
Figure \ref{fig9} ,\ref{fig10},\ref{fig11},\ref{fig12} and \ref{fig13}  shows the graphical representation of textual dataset.


\vfill\pagebreak
\paragraph{ Questionnaire Description}
To develop the dataset for this research, a survey was conducted to collect both textual responses and emotional data via EEG sensors, focusing to identify the relationship between advertisement impressions and purchase intent. For survey based dataset the questionnaire was divided into three sections—demographic information, advertisement details, and the SAM scale—capturing data on visual appeal, engagement, duration, and message relevance. Participants answered specific questions such as: "What do you like about this advertisement?", "Is the advertisement believable? ", "The ad's message is relevant to me," "Are you currently using this product?","What do you like about this advertisement?", "What kind of impression do you take away from this ad?", "Based on this advertisement, how likely would you be to purchase this product the next time you need any product of this category?" and "Was the advertisement visually appealing and engaging?" etc. These combined metrics allow for a comprehensive analysis of how specific advertisement attributes and perceived benefits influence consumer behavior and the understandability of the intended message.

\paragraph{Advertisement Information:}  Advertisement is not confined to a single industry. The stimulus set comprises 10 video advertisements drawn from five product categories: food and beverage (four advertisements), telecommunications and mobile services (two), personal care (two), consumer electronics (one), and household products (one).  The advertisement information is basically for identifying the features that are necessary for making an advertisement successful. For analyzing the advertisement part, we classified the questions into three scales: Dominance, Valence, and Arousal.

Valence: Valence is the positive or negative effect of any situation. Valence indicates how positive the news is or  how positive the visual representation is. It can also be negative. In our questionnaire, some questions were asked to measure valence.

Dominance: Dominance is the representation of the dominant nature of emotion or the control of emotion. Emotions can be classified into two types: submissive and dominant. For example, anger is a dominant emotion, whereas fear is known as a submissive emotion.

Arousal: Arousal is the measurement of how exciting or calm the information is. In our questionnaire, the participants were asked whether the advertisements were relevant or not and whether the messages of the advertisements were believable or not. The answers were classified into five sections: strongly disagree, disagree, neutral, agree, and strongly agree.

SAM Scale Survey: The SAM scale survey is used to measure the excitement, pleasure, and dependency level of the information.

\begin{figure} [h!]
    \centering
    \includegraphics[width=0.9\linewidth]{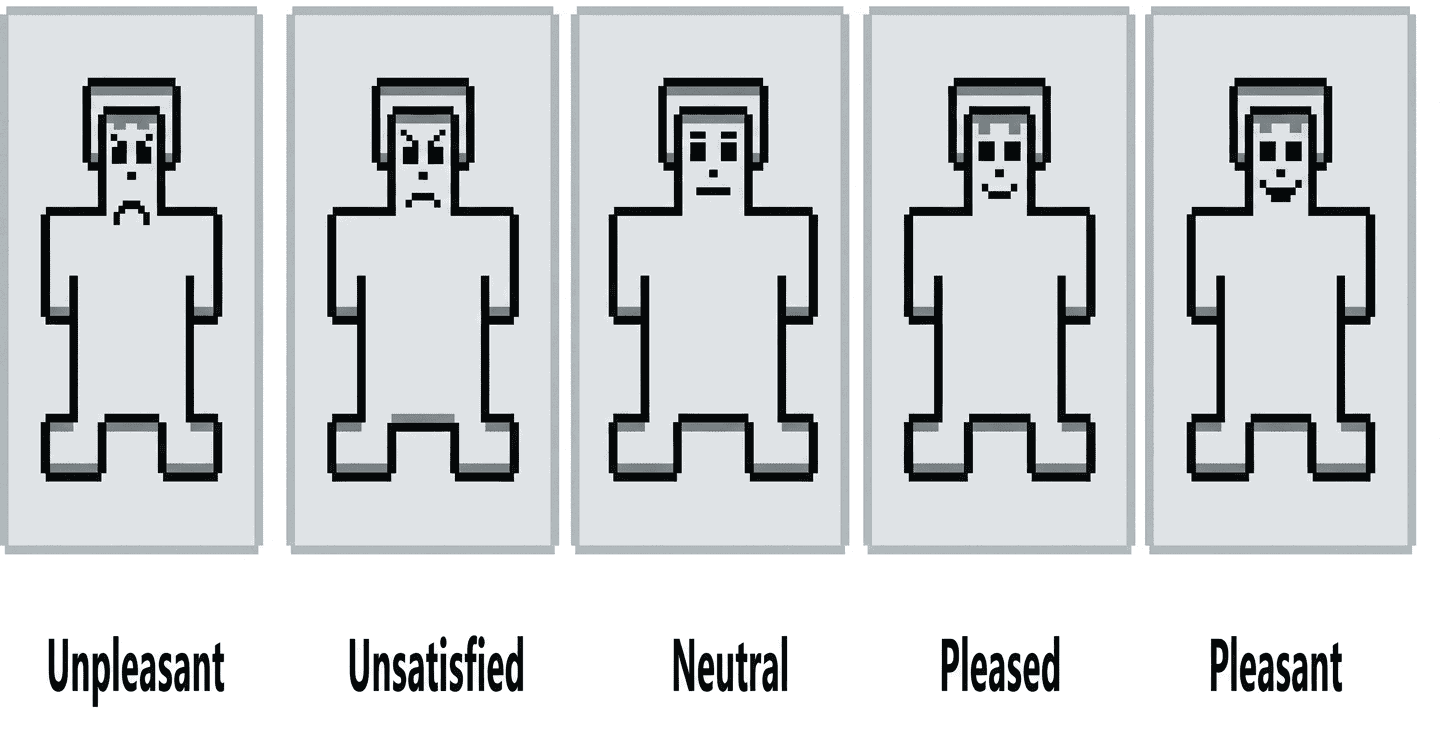}
    \caption{SAM scale of pleasure level}
    \label{fig14}
\end{figure}

Figure \ref{fig14}  the pleasure level of any information can be classified from unpleasant to pleasant. There are also unsatisfied, neutral, and pleased states. These levels can be evaluated based on what people admire in an advertisement. People may buy a product if the advertisement seems pleasant to them. If they are unsatisfied, they may not develop any positive attraction toward the product. As a result, the product may not bring profit to the organization in the end. 

\begin{figure} [h!]
    \centering
    \includegraphics[width=0.9\linewidth]{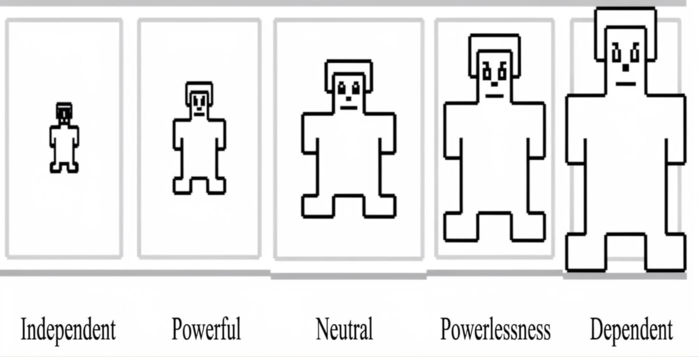}
    \caption{SAM scale of Dependency level }
    \label{fig15}
\end{figure}

Figure \ref{fig15} dependency level is the measurement of how dependent people are on buying a product after watching an advertisement. People buy products for their own benefit. Sometimes they purchase products without seeing any advertisement or any type of marketing. They purchase them for their own purposes. When they see an advertisement and decide to buy the product, it creates a dependency between the product and the advertisement. Higher dependency is termed as dependent, whereas lower dependency is termed as independent. Less than neutral is considered power, and more than neutral is considered powerlessness.

\begin{figure} [h!]
    \centering
    \includegraphics[width=0.9\linewidth]{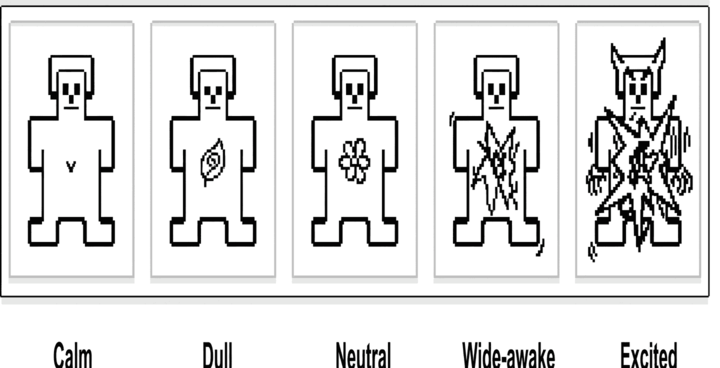}
    \caption{SAM scale of Excitement level }
    \label{fig16}
\end{figure}

Figure \ref{fig16} shows the excitement level of any advertisement also helps evaluate the purchase rate of a product and the impression the product creates in people’s minds after seeing the advertisement. Lower excitement is known as calm, whereas higher excitement is considered excited. Less than neutral excitement content is labeled as dull, and more than neutral is considered wide awake. There are some advertisements that may be less exciting but still create a good impression. This is an exceptional case. It depends on the content of the advertisement and the message the organization wants to deliver through the visual presentation. 

\paragraph{Data Analysis :}

Cronbach’s alpha is  used to check the reliability quality or a composite score's internal consistency . Cronbach’s alpha gives a basic method to assess whether a score is solid or not \cite{stat_solutions_cronbach}.

\begin{equation} 
\alpha = \frac{N \cdot \bar{c}}{\bar{v} + (N - 1) \cdot \bar{c}}
\end{equation}

where

$\alpha$ is the standardized Cronbach's alpha coefficient;

$N$ denotes total number of items in the scale;

$\bar{c}$ is the average covariance between all unique pairs of items;

$\bar{v}$ is the  average variance of the items.

Table \ref{tab2}  shows the Cronbach's Alpha values for assessing the internal consistency.

\begin{table}[h!]
\centering
\caption{For alpha values}
\label{tab2}
\begin{tabular}{|l|l|}
\hline
Cronbach’s Alpha                           & Internal Consistency \\ \hline
alpha =\textgreater 0.9                    & Excellent            \\ \hline
0.9 =\textgreater alpha =\textgreater{}0.8 & Good                 \\ \hline
0.8 =\textgreater alpha =\textgreater{}0.7 & Acceptable           \\ \hline
0.7 =\textgreater alpha =\textgreater{}0.6 & Questionable         \\ \hline
0.6 =\textgreater alpha =\textgreater{}0.5 & Poor                 \\ \hline
0.5 =\textgreater alpha                    & Unacceptable         \\ \hline
\end{tabular}

\end{table}

Table \ref{tab3}  -\ref{tab6} shows the result of Impression and purchased using Cronbach Alpha

\begin{table}[h!]
\centering
\caption{Cronbach’s Alpha on Purchased}
\label{tab3}
\begin{tabular}{|l|l|l|l|}
\hline
\textbf{Dataset} & \textbf{Value=\textgreater{}0.7} & \textbf{Value=\textgreater{}0.6} & \textbf{Value=\textgreater{}0.5} \\ \hline
Textual Dataset  & 0                                & 2                                & 3                                \\ \hline
\end{tabular}

\end{table}

\begin{table}[htbp]
    \centering
    \caption{Cronbach’s Alpha features on Purchased}
    \label{tab4}
    \begin{tabular}{|>{\raggedright\arraybackslash}p{2.1cm}|>{\raggedright\arraybackslash}p{1.8cm}|>{\raggedright\arraybackslash}p{2.4cm}|>{\raggedright\arraybackslash}p{3.2cm}|}
        \hline
        \textbf{Dataset} & \textbf{Value $\ge$ 0.7} & \textbf{Value $\ge$ 0.6} & \textbf{Value $\ge$ 0.5} \\ \hline
        Textual dataset & & Convinced, Pleasure & Impression, Appealing, And, Engaging, Preferred \\ \hline
    \end{tabular}
\end{table}

\begin{table}[h!]
\centering
\caption{Cronbach’s Alpha on Impression }
\label{tab5}
\begin{tabular}{|l|l|l|l|}
\hline
\textbf{Dataset} & \textbf{Value=\textgreater{}0.7} & \textbf{Value=\textgreater{}0.6} & \textbf{Value=\textgreater{}0.5} \\ \hline
Textual Dataset  & 2                                & 6                                & 3                                \\ \hline
\end{tabular}

\end{table}

\begin{table}[h!]
\centering
\caption{Cronbach’s alpha features on Impression}
\label{tab6}
\begin{tabular}{|l|l|l|l|}
\hline
\textbf{Dataset} & \textbf{\begin{tabular}[c]{@{}l@{}}Value=\textgreater{}0.7\\    \\ features\end{tabular}} & \textbf{\begin{tabular}[c]{@{}l@{}}Value=\textgreater{}0.6\\    \\ features\end{tabular}}                                                                                 & \textbf{\begin{tabular}[c]{@{}l@{}}Value=\textgreater{}0.5\\    \\ features\end{tabular}}                                 \\ \hline
Textual Dataset  & \begin{tabular}[c]{@{}l@{}}Preferred,\\    \\ Pleasure\end{tabular}                       & \begin{tabular}[c]{@{}l@{}}Ad status,\\    \\ Appealing and\\    \\ Engaging,\\    \\ Convinced,\\    \\ Understandable,\\    \\ Relevant,\\    \\ Purchased\end{tabular} & \begin{tabular}[c]{@{}l@{}}Conveyed\\    \\ Message,\\    \\ Believable\\    \\ Benefits,\\    \\ Excitement\end{tabular} \\ \hline
\end{tabular}

\end{table}

\vfill\pagebreak

The Shapiro-Wilk test assesses whether sample data follows a normal distribution. Low -values indicate non-normal distribution. If  $p$ value at or below 0.05 then it rejects the hypothesis of normality, Failing the normality test permits you to state that the data does not fit the normal distribution.  Passing the normality test only allows you to state that no significant departure from normality was found\cite{statisticshowto_shapiro}. 

\begin{equation} 
W = \frac{\left(\sum_{i=1}^{n} a_{i} x_{(i)}\right)^{2}}{\sum_{i=1}^{n} \left(x_{i} - \overline{x}\right)^{2}}
\end{equation}

where

$W$ is the Shapiro-Wilk test statistic value;

$n$ is the total number of observations;

$x_{i}$ is the $i$-th raw observation in the sample;

$\bar{x}$ is the sample mean of all observations;

$x_{(i)}$ is the $i$-th order statistic, representing the $i$-th smallest value in the sorted sample;

$a_{i}$ is the $i$-th Shapiro-Wilk weight, which is derived from the expected values of the order statistics of standard normal variables.

Table \ref{tab7} shows the Shapiro-Wilk test result of textual dataset.

\begin{table}[h!]
\centering
\caption{Shapiro-Wilk test Result of textual dataset}
\label{tab7}
\begin{tabular}{|l|l|l|}
\hline
\textbf{Dataset}         & \textbf{Statistical Value} & \textbf{P-value} \\ \hline
\textbf{Textual Dataset} & 0.7707& $1.7920 \times e^{-16}$\\ \hline
\end{tabular}

\end{table}

\subsubsection{EEG Sensor Dataset Description}

The EEG sensor dataset is made up of the values of sensor data and the reviews we got from participants, such as impressions of the advertisements and the purchase rate according to the advertisements. As we mentioned, the participants needed to watch 10 videos and had to give reviews according to them. There were 28 participants out of the 202 participants in the textual survey who agreed to participate in the EEG study. . Among the 28 participants, 11 participants were female and 17 were male. We calculated the values of mean, median, and entropy of each advertisement for each participant. We  worked on 14  channels EEG sensor. So, we got 3 values from each channel: mean, median, and entropy. Then, we related the impression and purchase rate with the sensor channel values. 

\begin{figure} [h!]
    \centering
    \includegraphics[width=0.8\linewidth]{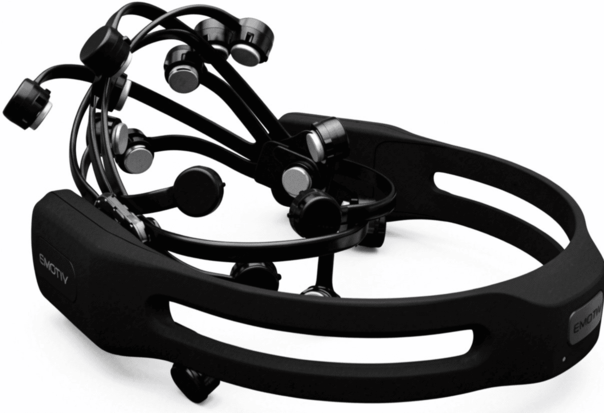}
    \caption{EEG Sensor }
    \label{fig17}
\end{figure}

\paragraph{EEG Sensor:} Figure \ref{fig17} shows that the electroencephalogram (EEG) reads the brain’s electrical activity from humans. Signals generated by the nerve cells are called motion potentials. They move through a bridge called the synapse from one brain cell to another. A synapse connects the dendrites of each brain cell to another. Different molecules called neurotransmitters help overcome the differences in the signals that might have been changed or lost. Simply speaking, to maintain a balance among each of these neurotransmitters, the brain has to go through a lot of hardship. EEG test measurements are quite low as they are written in microvolt (V) with high-scale frequencies up to about 30 Hertz (Hz) \cite{Emotiv2019EPOC}.

Digitized EEG signals are manipulated to vary the paste-up ‘online’ at the time of recording or ‘offline’ when the recording is completed. This ‘remonstrating’ is accomplished by recording all electroencephalogram channels with a typical reference conductor. Notwithstanding the paste-up accustomed to show the information while it is being recorded, the information is kept in the PC memory in a common reference model. 
Table \ref{tab8} shows different types of waves and it's range
\begin{table}[h!]
\centering
\caption{Ranges of different waves}
\label{tab8}
\begin{tabular}{|l|l|}
\hline
\textbf{Range of frequency} & \textbf{Different types of Waves}\\ \hline
14Hz - 30Hz                       & Beta                        \\ \hline
7Hz – 13Hz                        & Alpha                       \\ \hline
4Hz – 7Hz                         & Theta                       \\ \hline
Above 30Hz& Gamma                       \\ \hline
\end{tabular}

\end{table}
This makes it possible to present the recorded information in different montage configurations at a later stage. As digital systems preserve analog signals in numerical form, remontaging can be carried out through a straightforward subtraction process that removes the shared reference component. 

Figure \ref{fig17} Shows the EEG sensor which we used in our research for survey. It helps to find out the change of human emotion.

For data collection, we conducted a survey procedure involving 28 participants. First, we checked the connectivity of the sensors. We aimed for 100\% channel connectivity.

Figure \ref{fig18} below shows the connectivity check of the EEG sensor in EmotivPro version 2.2.3 application. As we get 100 percent connectivity, all the channels are showing green. We had to set the reference point first. Then we set other channels.

The figure \ref{fig19} shows the signals of different channels of EEG sensor. The signals fluctuate according to the human reaction. As we showed 10 videos to the participants, they had different emotional stage for different advertisement.

\begin{figure} [h!]
    \centering
    \includegraphics[width=1\linewidth]{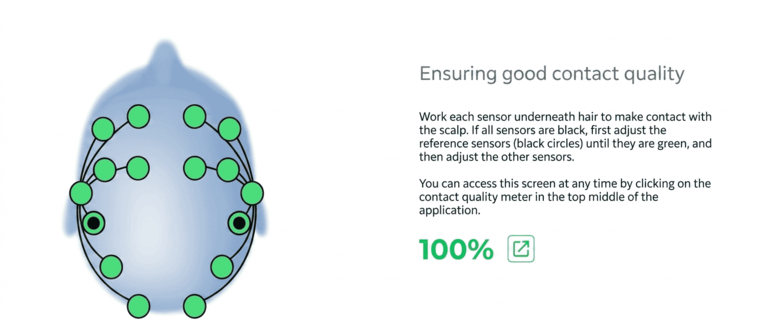}
    \caption{Connectivity test of EEG sensor }
    \label{fig18}
\end{figure}

\begin{figure} [h!]
    \centering
    \includegraphics[width=1\linewidth]{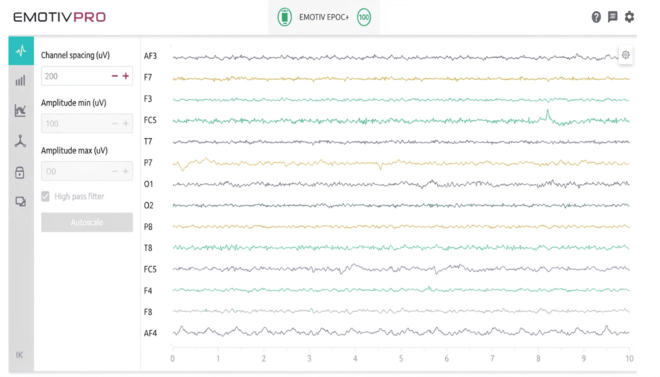}
    \caption{EEG Channels signal }
    \label{fig19}
\end{figure}

\paragraph{EEG Sensor Dataset}

\begin{figure} [h!]
     \centering
     \includegraphics[width=1\linewidth]{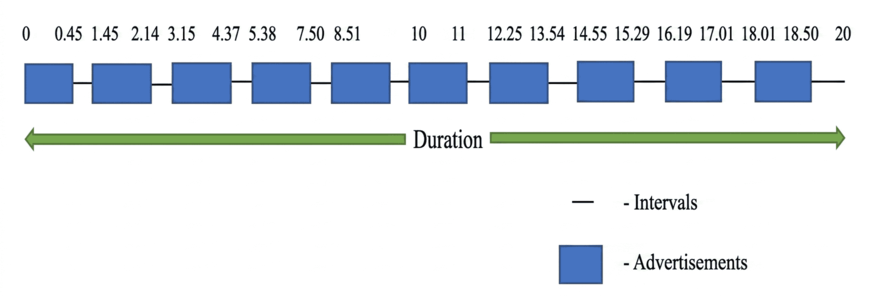}
     \caption{Mapping of advertisements }
     \label{fig20}
 \end{figure}

We showed the participants 10 videos, from which the EEG data was collected. There was an interval between every two videos; as shown in  Figure \ref{fig20}  shows the interval time was between 50 to 60 seconds. During this period, participants answered two questions regarding the preceding video, focusing on their purchase intention and overall impression of the advertisement. The Purchased column also contains five possible values but later we have converted it into three possible values: 0, 1, and 2. Here, 0 represents not being interested in purchasing, 1 represents being interested in purchasing, and 2 represents a neutral response. Similarly, the Impression column also contains five possible values but later we have converted it into three possible values: 0, 1, and 2, where 0 represents a negative impression, 1 represents a positive impression, and 2 represents a neutral impression. However, The purpose of this interval, also known as the neutral period, was to clear any previous emotions or brain activity triggered by the earlier advertisement.

Our work focuses primarily on arousal and valence. The sensor data processed four types of waves: alpha, beta, gamma, and theta.

\begin{figure}[h!]

        \centering
        \includegraphics[width=.6\linewidth]{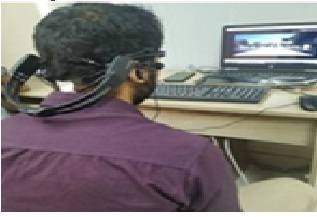}
        \caption{EEG Sensor data Collection}
        \label{fig21}
\end{figure}

\begin{figure}[h!]
        \centering
        \includegraphics[width=.6\linewidth]{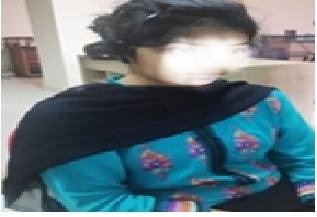}
        \caption{EEG Sensor data Collection}
        \label{fig22}
\end{figure}

Figure \ref{fig21} and \ref{fig22}  show the data collection from the EEG sensor, where we mapped the entire video duration. In the initial phase, when the sensor began recording data, several steps were taken to ensure the participant remained in a neutral emotional state. Specifically, the participants were required to keep their eyes open for 15 seconds, followed by closing their eyes for another 15 seconds.

\vfill\pagebreak
And 5 seconds for starting the video and recording start. So 35 seconds is considered as preparation phase. After the preparation phase the first advertisement started

\subsubsection{Feature Selection}
To identify the key elements that constitute a perfect advertisement, this research utilizes the Chi-Square algorithm for feature selection. The initial feature set includes impression, ad status, conveyed message, preferred, appealing and engaging, pleasure, dependency, excitement, purchased, understandable, duration, believable benefits, relevant, and convinced. The main objective is to predict two specific target features: impression and purchased. Because the remaining features do not share an equal dependency with both targets, a feature extraction algorithm is applied after identifying the most significant variables. This same approach was implemented for the emotional dataset, where five questions were evaluated for each video. Feature extraction was similarly conducted on the sensor value data, and the final analysis of these combined data points will yield the expected research output.

\paragraph{\textbf{Chi Square:}}

The Chi-square test is commonly used to examine whether a significant association exists between categorical variables. Its null hypothesis assumes that the variables are independent, meaning there is no significant relationship between them within the population. \cite{stat_solutions_chisquare}. Calculating the Chi-square statistic is relatively simple and follows a straightforward process: 

\begin{equation}
\chi^2 = \sum \frac{(f_o - f_e)^2}{f_e} 
\end{equation}
where

$\chi^2$ is the Chi-square test statistic;

$f_o$ is the observed frequency of a given category;

$f_e$ is the expected frequency of a given category under the null hypothesis.

As described in the equation, Chi-square statistic is measures the difference between the actual results and the values that would be expected if the variables were independent.

\begin{figure}[h!]
    \centering
    \includegraphics[width=1\linewidth]{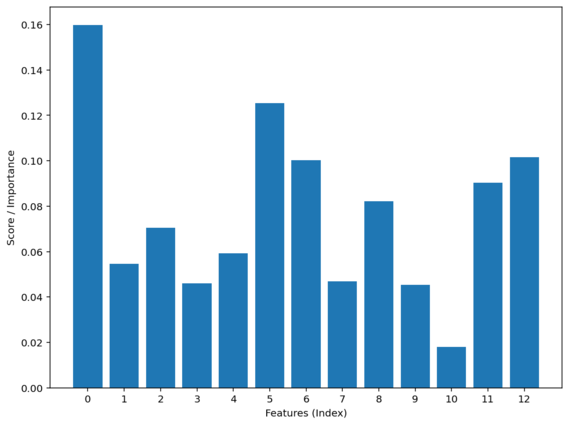}
    \caption{Chi-square result of features on Purchased}
    \label{fig23}
\end{figure}

\begin{figure} [h!]
    \centering
    \includegraphics[width=1\linewidth]{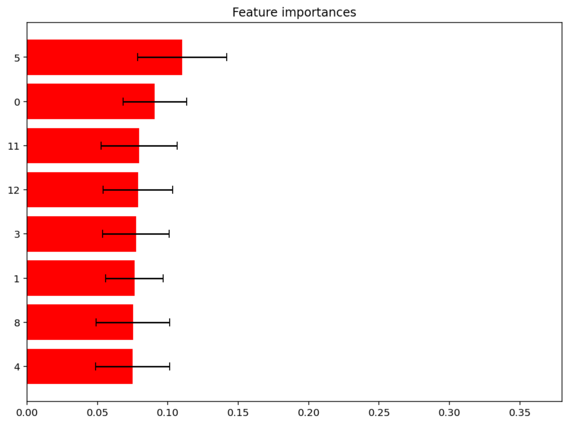}
    \caption{Chi-square result of important features on Purchased }
    \label{fig24}
\end{figure}

\begin{figure} [h!]
    \centering
    \includegraphics[width=1\linewidth]{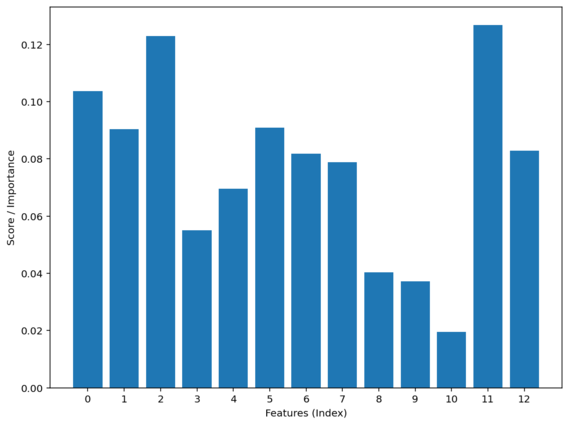}
    \caption{Chi-square result of features on Impression}
    \label{fig25}
\end{figure}

\begin{figure} [h!]
    \centering
    \includegraphics[width=1\linewidth]{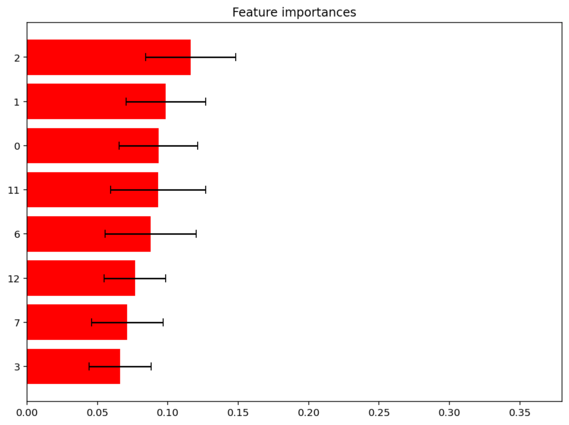}
    \caption{Chi-square result of important features on Impression }
    \label{fig26}
\end{figure}

Figures  \ref{fig23} , \ref{fig24}, \ref{fig25}  and \ref{fig26} show the Chi-square feature extraction results of the textual dataset. Here we also identify the important features based on Purchased and Impression.

 Important features on Purchased based [“Impression”, “convinced”, “duration”,“dependency”, “conveyed message”, “appealing and engaging”]. 
Important features on Impression based [“believable”, “Convinced”, “impression”, “excitement”, “purchased”, “understandable”, “duration”, “relevant”]

\subsection{Model Selection}

\subsubsection{Ensemble Learning using Voting Classifier:}
To improve predictive accuracy and reduce model-specific variance, an ensemble learning approach based on a voting strategy will be employed. This approach applies the concept of collective intelligence by integrating multiple distinct base estimators into a single, robust predictive model. In this study, Hard Voting (Majority Voting) techniques will be evaluated.\cite{Sunday2025}

Mathematically, for a hard voting ensemble of M classifiers predicting a class label $y \in \{1, \dots, C\},$ the final predicted class $\hat{y}$ is determined by a majority vote:

\begin{equation}
    \hat{y} = \arg\max_{c \in \{1, \dots, C\}} \sum_{m=1}^{M} I(f_m(x) = c)
\end{equation}

where

$f_m$ =base model function;

x= input data;

M= total number of base model;

$\hat{y}$ = predicted class label

\paragraph{Support Vector machine}
Support Vector Machines (SVMs) are supervised learning models used for classification and regression by finding an optimal boundary, or hyperplane, that separates different data classes in a multi dimensional space. Rather than just aiming for raw accuracy, the algorithm focuses on maximizing the margin the empty buffer zone between classes with its exact position dictated by critical data points known as support vectors \cite{stackexchange_svm_2012}. When real world data cannot be cleanly separated by a simple line or flat plane, SVMs use the kernel trick to mathematically project the data into a higher-dimensional space where a linear boundary becomes possible. Because they prioritize keeping this safety margin as wide as possible rather than fitting every training point perfectly, SVMs naturally resist overfitting, making them exceptionally reliable for complex and high-dimensional datasets \cite{ray_svm_2025}.

\paragraph{Random Forest}
Random forests, frequently referred to as random decision forests, are a powerful ensemble learning technique utilized for both classification and regression tasks. Operating as a supervised algorithm, it builds a forest comprising multiple individual decision trees during training, combining their collective insights to deliver much more stable and accurate predictions than any single tree could achieve on its own.
These trees can be thought of as a series of yes/no questions about the data that eventually lead to a predicted class. This model is an interpretative model as it works just like a real-life scenario: a bunch of questions are asked and, based on the answers, a decision is made. The core concept of the random forest algorithm is simple but fundamental, as it focuses on the wisdom of the crowds. We inject randomness to increase diversity among individual decision trees, thereby reducing their correlation and enhancing the overall predictive performance of the Random Forest model.
 \cite{dataaspirant_random_forest_2017}.

\paragraph{Logistic Regression}

Logistic regression is a statistical technique of evaluating a sample
in which one or more independent variables are used to
evaluate a conclusion. The effect is calculated using a dichotomous
factor. It is used to determine a binary outcome
given an independent set of variables. A decision threshold can be set to determine the class to which a given data point belongs to.  For example, if value
0.5, then consider the item worth purchasing or else- as not
purchasing. Decision boundaries can be either linear or nonlinear forms. More complex boundaries can be achieved by increasing the degree of the polynomial.
 There are two steps
behind the math of logistic function. Classifying inputs to
be in class zero or one. Defining a boundary values for
the odds The threshold value can be chosen as per the problem
is being solved. Threshold values are important factors
and to choose one effectively confusion matrix is an effective
mean. Four key parts of confusion matrix,  TN(True Negative)
 TF(True Positive)  FF(False Positive)  FN(False
Negative) And from them we find, Accuracy = (TP+TN)/total
No of Classified Item = (TP+TN)/ (TP+TN+FP+FN) Precision
= TP/ (TP+FP) Recall = TP/ (TP+FN) f1-score = 2*((precision*
recall)/(precision+recall))\cite{towardsdatascience_logistic_regression}

\paragraph{Gradient Boosting}

Gradient Boosting Classifier (GBC) is a sequential ensemble learning algorithm that builds predictive models by iteratively combining weak decision trees to minimize a differentiable loss function via gradient descent. Unlike parallel ensemble techniques such as Random Forests, GBC trains each consecutive tree on the negative gradients (pseudo-residuals) of the preceding model, continuously refining leaf node scaling parameters ($\gamma_j$) to optimize the decision boundary and systematically reduce model bias. For research model selection, GBC serves as a highly robust, state-of-the-art baseline for complex tabular datasets, offering superior accuracy when key hyperparameters—such as learning rate, tree depth, and total estimators—are tuned to balance the bias-variance trade-off against overfitting. \cite{Chen2024}

\subsubsection{1D CNN}
For sequential and time-series modeling, the one-dimensional convolutional neural network (1D CNN) is selected for its exceptional ability to automatically extract localized temporal patterns and salient features without requiring manual feature engineering . By sliding convolutional filters across the temporal axis, the architecture efficiently captures short-term dependencies and hierarchical local representations, while pooling layers provide invariance to minor temporal shifts and reduce dimensionality. Furthermore, relative to heavy recurrent models or two-dimensional architectures, 1D CNNs offer high computational efficiency and a reduced parameter footprint, making them optimal for real-time sequential analysis, biosignal classification, and edge-oriented anomaly detection tasks.\cite{Ige2024}

\subsubsection{EEGNet} For electroencephalogram (EEG) signal decoding and multi-channel neural dynamics modeling, EEGNet is selected as the baseline architecture due to its domain-tailored, compact convolutional design specifically optimized for brain-computer interfaces (BCIs) and neurophysiological signal classification. Unlike standard two-dimensional CNNs, EEGNet incorporates temporal convolutions to extract frequency-specific features alongside depth wise and separable convolutions to learn spatial filters across multi-channel EEG layouts, effectively encapsulating traditional signal processing concepts such as optimal spatial filtering and frequency band-pass responses. Furthermore, its parameter-efficient structure significantly reduces computational overhead, mitigates severe overfitting on small-sample neuroimaging datasets, and maintains robust cross-subject generalization across diverse paradigms, making it an ideal candidate for feature extraction and benchmark model selection.\cite{lawhern2018eegnet}

\subsubsection{Model Evaluation}
In this study, the model was evaluated using several widely adopted performance metrics, including accuracy, F1-score, and loss. Accuracy measures the proportion of correctly classified instances across all classes, providing an overall assessment of the model's predictive performance. 

\begin{equation}
\label{eq:5}
\text{Accuracy} = \frac{TP + TN}{TP + TN + FP + FN}
\end{equation}

Precision indicates the proportion of positive predictions that are actually correct, whereas recall represents the proportion of actual positive instances that the model successfully identifies. The F1-score combines these two metrics through their harmonic mean, providing a balanced measure of the model's performance. 

\begin{equation}
\label{eq:6}
\text{Precision} = \frac{TP}{TP + FP}
\end{equation}

\begin{equation}
\label{eq:7}
\text{Recall} = \frac{TP}{TP + FN}
\end{equation}
\begin{equation}
\label{eq:8}
\text{F1 score} = \frac{2 \times \text{Precision} \times \text{Recall}}{\text{Precision} + \text{Recall}}
\end{equation}

In equations \ref{eq:5}-\ref{eq:8}, TP denotes true positives, TN denotes true negatives, FP denotes false positives, and FN denotes false negatives.

\subsubsection{Ethics Statement}
The study protocol and data collection procedures received ethical approval from the Institutional Review Board (IRB) of the BRAC James P. Grant School of Public Health, BRAC University (Protocol Number: IRB-2026-ES-23). Participation was voluntary, and both written and verbal informed consent were obtained from all participants before data collection. Participants were informed about the study's purpose, scope, and objectives before providing consent. They were also made aware of their right to discontinue participation at any stage of the study without providing a reason, in accordance with the ethical guidelines of BRAC University.

\section{RESULT ANALYSIS }
  
\subsection{ROC Curve:} Evaluating the effectiveness of a machine learning model requires appropriate performance assessment techniques. For classification tasks involving multiple classes, the multiclass Receiver Operating Characteristic (ROC) curve provides a useful means of examining the model's predictive capability across different decision thresholds. The Area Under the Curve (AUC) is commonly used as a quantitative measure to summarize the model's ability to distinguish between individual classes. A larger AUC value generally indicates stronger discriminatory performance, whereas a value approaching zero suggests poor class separation. An AUC of approximately 0.5 indicates that the model has limited discriminative ability and performs similarly to random classification. In multiclass classification, these measurements help assess how effectively the model separates each target category from the remaining categories. Sensitivity and specificity are also important evaluation measures. Sensitivity describes the proportion of actual positive instances correctly identified, while specificity measures the proportion of negative instances correctly classified. These two measures are inversely related in many classification settings, meaning that improving sensitivity may lead to a reduction in specificity, depending on the selected decision threshold \cite{steen_auc_roc_2020}.
\begin{figure} [h!]
    \centering
    \includegraphics[width=0.9\linewidth, height=7cm]{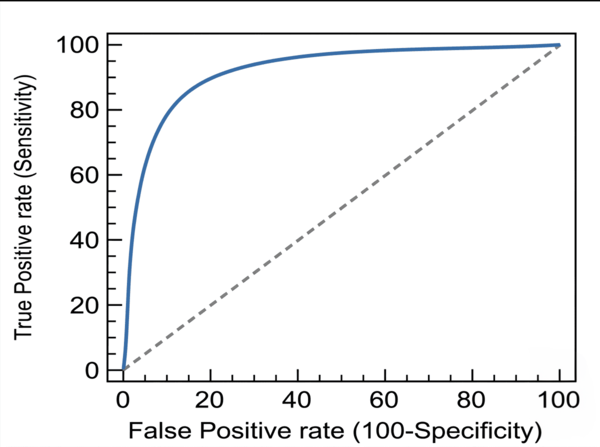} 
    \caption{ROC Curve.}
    \label{fig27}
\end{figure}
Figure \ref{fig27} shows that poor model has an AUC close to 0, which implies it has the worst separability score. In fact, this means the result is being inverted; it predicts 0s as 1s and 1s as 0s. When the AUC is 0.5, it indicates that the model has no ability to distinguish between classes at all. Sensitivity and specificity are inversely related; therefore, when we increase sensitivity, there is a reduction in specificity, and vice versa.

\begin{figure}[h!]
    \centering
    \includegraphics[width=1\linewidth]{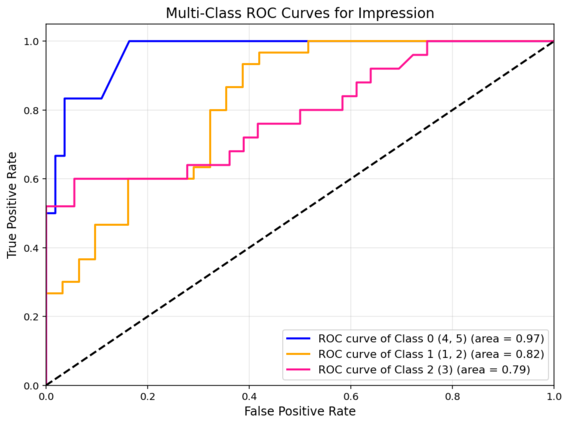}
    \caption{ROC curve based on Impression for the textual dataset}
    \label{fig28}
\end{figure}

\begin{figure}[h!]
    \centering
    \includegraphics[width=1\linewidth]{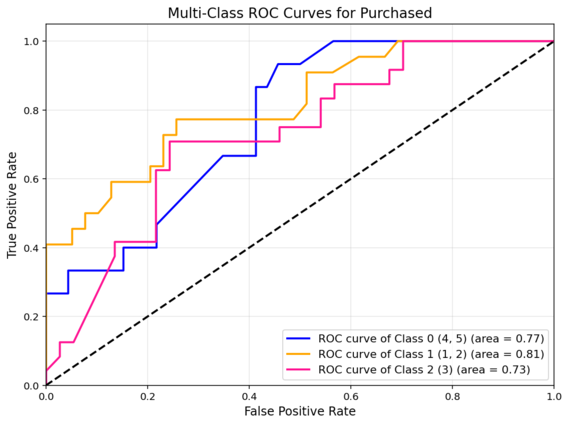}
    \caption{ROC curve based on Purchased for the textual dataset}
    \label{fig29}
\end{figure}

Figure \ref{fig28} shows the ROC curves for Impression and Figure \ref{fig29} shows the ROC curve for Purchased

\subsection{Result Analysis: }
\subsubsection{Textual dataset result analysis:}
In this part we scale the Impression and Purchase features of the dataset 0 to 2. For Purchased,  0 represents not being interested in purchasing, 1 represents being interested in purchasing, and 2 represents a neutral response. For impression, 0 represents a negative impression, 1 represents a positive impression, and 2 represents a neutral impression. 
Table \ref{tab9} shows result for purchased  and Table \ref{tab10} shows result for impression using the voting ensemble technique

\begin{table}[htbp]
\caption{Results of the Voting Ensemble Model for Purchase Prediction on the Textual Dataset }
\label{tab9}
\centering
\begin{tabular}{|c|c|c|c|c|}
\hline
 & & precision & recall & f1-score \\ \hline
 & 0 & 0.80 & 0.33 & 0.47 \\ \hline
 & 1 & 0.62 & 0.67 & 0.64 \\ \hline
 & 2 & 0.61 & 0.82 & 0.70 \\ \hline
Accuracy & &  &  & 0.65 \\ \hline
\begin{tabular}[c]{@{}c@{}}Weighted\\ average\end{tabular} & & 0.67 & 0.63 & 0.62 \\ \hline
\end{tabular}
\end{table}

\begin{table}[htbp]
\caption{Results of the Voting Ensemble Model for Impression Prediction on the Textual Dataset}
\label{tab10}
\centering
\begin{tabular}{|c|c|c|c|c|}
\hline
 & & precision & recall & f1-score \\ \hline
 & 0 & 1.00 & 0.40 & 0.57 \\ \hline
 & 1 & 0.58 & 0.88 & 0.70 \\ \hline
 & 2 & 0.85 & 0.58 & 0.69 \\ \hline
\begin{tabular}[c]{@{}c@{}}Accuracy\end{tabular} & &  &  & 0.68 \\ \hline
\begin{tabular}[c]{@{}c@{}}Weighted\\ average\end{tabular} & & 0.75 & 0.68 & 0.68 \\ \hline
\end{tabular}
\end{table}

\subsubsection{EEG sensor dataset result analysis}

Table \ref{tab11} shows the result of 1D-CNN and Table \ref{tab12} shows the result of EEGNet

\begin{table*}[htbp]
    \centering
    \caption{Results of the 1D-CNN Algorithm for Purchase and Impression Prediction on the EEG Dataset }
    \label{tab11}
    \begin{tabular}{|l|c|c|c|c|c|c|c|}
        \hline
        \multicolumn{2}{|c|}{\multirow{2}{*}{}} & \multicolumn{3}{c|}{Purchased} & \multicolumn{3}{c|}{Impression} \\ \cline{3-8} 
        \multicolumn{2}{|c|}{} & Precision & recall & F1-score & Precision & recall & F1-score \\ \hline
        & 0 & 0.83 & 0.85 & 0.84 & 0.91 & 0.94 & 0.93 \\ \hline
        & 1 & 0.88 & 0.85 & 0.86 & 0.83 & 0.73 & 0.78 \\ \hline
        & 2 & 0.72 & 0.72 & 0.72 & 0.69 & 0.64 & 0.66 \\ \hline
        Accuracy & & & & .80 & & & 0.88 \\ \hline
        Weighted & & \multirow{2}{*}{0.82} & \multirow{2}{*}{0.82} & \multirow{2}{*}{0.82} & \multirow{2}{*}{0.87} & \multirow{2}{*}{0.88} & \multirow{2}{*}{0.88} \\ 
        average & & & & & & & \\ \hline
    \end{tabular}
\end{table*}

\begin{table*}[htbp]
    \centering
    \caption{Results of the EEGNet Algorithm for Purchase and Impression Prediction on the EEG Dataset }
    \label{tab12}
    \begin{tabular}{|l|c|c|c|c|c|c|c|}
        \hline
        \multicolumn{2}{|c|}{\multirow{2}{*}{}} & \multicolumn{3}{c|}{Purchased} & \multicolumn{3}{c|}{Impression} \\ \cline{3-8} 
        \multicolumn{2}{|c|}{} & Precision & recall & F1-score & Precision & recall & F1-score \\ \hline
        & 0 & 0.84 & 0.79 & 0.82 & 0.91 & 0.93 & 0.92 \\ \hline
        & 1 & 0.85 & 0.79 & 0.82 & 0.67 & 0.69 & 0.68 \\ \hline
        & 2 & 0.67 & 0.74 & 0.70 & 0.63 & 0.59 & 0.61 \\ \hline
        Accuracy & & & & .78 & & & 0.84 \\ \hline
        Weighted & & \multirow{2}{*}{0.78} & \multirow{2}{*}{0.78} & \multirow{2}{*}{0.78} & \multirow{2}{*}{0.83} & \multirow{2}{*}{0.84} & \multirow{2}{*}{0.83} \\ 
        average & & & & & & & \\ \hline
    \end{tabular}
\end{table*}

\vfill\pagebreak

\section{Conclusion}
This study successfully bridges the gap between conventional marketing feedback and neurobiological responses by introducing an integrated, data-driven multi-modal framework that combines textual survey metrics with EEG-derived emotional features to evaluate advertising effectiveness and predict consumer purchase intentions. By employing robust data processing pipelines—incorporating Cronbach's alpha, the Shapiro-Wilk test, and Chi-Square feature selection—alongside advanced machine learning and deep learning models such as the Voting Classifier, 1D-CNN, and EEGNet, the research effectively identified the latent factors underlying advertisement liking and consumer impressions. Specifically, the evaluation demonstrated that deep learning architectures like the 1D-CNN achieved strong predictive performance with an overall accuracy of 0.80 for purchase intent and 0.88 for consumer impressions. Ultimately, this comparative framework moves organizations beyond trial-and-error marketing toward data-driven decision-making, offering a scalable methodology to mitigate advertising risks and optimize consumer engagement in an increasingly competitive marketplace.

This study primarily relies on self-reported purchase intentions rather than actual purchasing behavior, which may not always reflect consumers' real-world decisions. Future research could incorporate real purchasing records or behavioral observations to validate the relationship between emotional responses and consumer decisions. Future investigations could also integrate additional physiological measurements, such as facial expression analysis, galvanic skin response (GSR), and photoplethysmography (PPG), alongside EEG signals to capture a broader range of emotional responses. Furthermore, expanding the range of advertisement categories, product industries, and cultural contexts would help determine whether the identified factors of advertisement liking remain consistent across different consumer groups and marketing environments.


\section*{Data Availability}

Data is available in a private Github repository https://github.com/Chandan-Kumar-Saha/Factor-Analysis. This repository is private because the dataset is IRB approved and the data will be submitted for publication

\section*{Financial disclosure}

None reported.

\section*{Conflict of interest}

The authors declare no potential conflict of interests.

\nolinenumbers

\bibliography{library}

\bibliographystyle{abbrv}

\end{document}